\documentclass[]{meta}

\usepackage{microtype}
\usepackage{graphicx}
\usepackage{booktabs}
\usepackage{multirow}
\usepackage{xspace}
\usepackage{hyperref}
\usepackage{amsmath}
\usepackage{amssymb}
\usepackage{listings}
\usepackage{pifont}
\usepackage[most]{tcolorbox}
\usetikzlibrary{positioning,fit,backgrounds,calc,arrows.meta}

\newcommand{\vtc}{\textsc{tc}\xspace}
\newcommand{\vtest}{\textsc{test}\xspace}
\newcommand{\vrubric}{\textsc{rubric}\xspace}

\newcommand{\tcat}{\textsc{tc}@1\xspace}
\newcommand{\testat}{\textsc{test}@1\xspace}
\newcommand{\tctest}{\textsc{tc}\,$\wedge$\,\textsc{test}\xspace}

\newcommand{\msmall}{\mbox{Muse-small}\xspace}
\newcommand{\editrl}{\mbox{EditRL}\xspace}
\newcommand{\ours}{\mbox{Muse-small}-\mbox{EditRL}\xspace}%
\newcommand{\msmax}{Muse Spark 1.3\xspace}%

\newcommand{\tsa}{test-synthesis agent\xspace}
\newcommand{\geok}{${\geq}$1k\xspace}
\newcommand{\hcell}[1]{\begin{tabular}[b]{@{}c@{}}#1\end{tabular}}%
\newcommand{\lcell}[1]{\begin{tabular}[c]{@{}l@{}}#1\end{tabular}}%

\newcommand{\cmark}{{\color{green!50!black}\ding{51}}}
\newcommand{\xmark}{{\color{red!75!black}\ding{55}}}
\lstdefinestyle{fig}{basicstyle=\ttfamily\scriptsize, columns=fullflexible, keepspaces=true, breaklines=true,
  breakindent=1em, showstringspaces=false, aboveskip=1pt, belowskip=1pt, xleftmargin=0pt, escapechar=@}

\newcommand{\reap}{REAP\xspace}

\usepackage[normalem]{ulem}

\usepackage{xcolor}

\begin{document}

\title{EditRL: Adapting Coding Agents to Proprietary Code with Static Analysis and Execution Feedback}

\author[1,*]{Vijayaraghavan Murali}
\author[1,*]{Shubham Ugare}
\author[2]{Pengcheng Yin}
\author[1]{Satish Chandra}
\affiliation[1]{Meta DevInfra}
\affiliation[2]{Meta TBD}

\correspondence{Vijayaraghavan Murali at \email{vijaymurali@meta.com}}

\abstract{
Reinforcement learning (RL) with execution feedback has improved coding agents on public benchmarks, where each task comes with a test. Such feedback could help agents adapt to languages and frameworks underrepresented in their training data. In proprietary codebases, however, most real-world editing tasks come without tests. Even when available, tests can miss a common consequence of unfamiliarity with the codebase: invalid API calls on unexecuted paths.
We present \editrl, which adapts coding agents to proprietary code through agentic RL on tasks mined from real developer--agent sessions. For each task, we synthesize a test and verify through execution that it fails before the reference edit and passes afterward. Our reward requires an edit to pass both a static check, the codebase's type checker, and a dynamic check, the synthesized test. The two signals are complementary: the static check detects invalid API uses even on unexecuted paths, while the dynamic check evaluates the intended behavior but only on the paths it exercises. Either alone can therefore reward an incorrect edit.
On held-out editing tasks from a large industrial monorepo, \editrl raises the share of edits that pass both checks from 71.7\% to 85.4\%, 8.9 points above \msmax, while using fewer tokens. The gains over the starting model grow with edit size, reaching 17.4 points on the largest edits. 
Ablations show that each signal alone improves primarily the check it rewards. Combining them yields roughly twice the pass@1 gain of static feedback alone and four times that of execution feedback alone.

}
\maketitle
\begingroup
  \renewcommand{\thefootnote}{\fnsymbol{footnote}}
  \footnotetext[1]{These authors contributed equally.}
\endgroup

\section{Introduction}
\label{sec:intro}

\begin{figure*}[t]
\centering
\begin{minipage}[t]{0.495\textwidth}
\begin{tcolorbox}[enhanced, colback=black!3, colframe=black!45, boxrule=0.5pt, arc=1.5pt, left=4pt, right=4pt, top=3pt, bottom=3pt, nobeforeafter, fontupper=\footnotesize\raggedright, equal height group=ex,
  title={\footnotesize\bfseries (a) The test passes; the type check catches the error}, coltitle=black, colbacktitle=black!10]
\textbf{Task} (Hack). Add an early exit to an eligibility check, returning null if a change can affect an experiment: if its repository is missing or is a configuration repository, if a changed file is experiment-related, or if a feature is on, the repository is the main one and a file is a candidate.

\smallskip
\textbf{\msmall} (never runs the type checker), excerpt:
\begin{lstlisting}[style=fig]
if ($repo === null || isConfig($repo)) return null;
foreach ($files as $f) {
  if (isExperimentFile($f)) return null;
}
if (featureOn($diff) &&
    $repo->getID() === RepoID::MAIN) {
  if (hasCandidates($files)) return null;
}
return true;
\end{lstlisting}
\textbf{Test} \cmark{} Its six cases cover the first conditions, but none turns the feature on, so \texttt{\&\&} short-circuits and \texttt{getID()} never runs.\\
\textbf{Type check} \xmark{} ``No instance method \texttt{getID} in \texttt{Repository}.''

\smallskip
\textbf{\ours} reads the ID from the version object, as the codebase does, and runs the type checker: ``No errors!''\\
\textbf{Test} \cmark{} \quad \textbf{Type check} \cmark
\end{tcolorbox}
\end{minipage}\hfill
\begin{minipage}[t]{0.495\textwidth}
\begin{tcolorbox}[enhanced, colback=black!3, colframe=black!45, boxrule=0.5pt, arc=1.5pt, left=4pt, right=4pt, top=3pt, bottom=3pt, nobeforeafter, fontupper=\footnotesize\raggedright, equal height group=ex,
  title={\footnotesize\bfseries (b) The type check passes; the test catches the error}, coltitle=black, colbacktitle=black!10]
\textbf{Task} (Flow). Create a gating module for a three-arm experiment with boolean parameters \texttt{redesign} and \texttt{sort\_by\_date}. Export \texttt{isRedesignEnabled()} and \texttt{isSortByDateEnabled()}, which read the parameters silently, and \texttt{logExposure()}.

\smallskip
\textbf{\msmall} (runs the type checker: ``Found 0 errors''):
\begin{lstlisting}[style=fig]
export function isSortByDateEnabled(): boolean {
  const on = exp.getBool('redesign', {silent: true});
  const byDate = exp.getBool('sort_by_date', {silent: true});
  return (on ?? false) && (byDate ?? false);
}
\end{lstlisting}
\textbf{Type check} \cmark\\
\textbf{Test} \xmark{} ``sort-by-date follows \texttt{sort\_by\_date} independently of \texttt{redesign}.''

\smallskip
\textbf{\ours} reads the parameter on its own:
\begin{lstlisting}[style=fig]
return exp.getBool('sort_by_date', {silent: true}) ?? false;
\end{lstlisting}
\textbf{Type check} \cmark{} \quad \textbf{Test} \cmark
\end{tcolorbox}
\end{minipage}
\caption{Two held-out tasks on which one check alone accepts a wrong edit of the starting model, \msmall (identifiers renamed). In (a), the test never enables the branch that calls a method that does not exist; in (b), the edit type-checks but couples two parameters that the task defines as independent. After training with \editrl on the conjunction of both checks, the same model passes both checks on both tasks.}
\label{fig:examples}
\end{figure*}

Coding agents built on large language models (LLMs) are increasingly trained with reinforcement learning (RL) on execution feedback~\citep{gehring2024rlef,wei2025swerl,pan2024swegym,jain2025r2egym,yang2025swesmith}. While these approaches have demonstrated substantial gains on public benchmarks, they also offer a promising avenue for adapting coding agents to programming languages and frameworks underrepresented in their training data. Extending these approaches to proprietary codebases, however, presents two challenges.

First, execution feedback is often unavailable. Existing approaches commonly rely on tests mined alongside commits from open-source repositories. In contrast, most tasks that developers actually give to coding agents come without tests. Second, execution feedback alone can be insufficient. Much of the code in proprietary repositories is written against internal frameworks and APIs absent from public data. Even models fluent in the programming language call methods that do not exist or use existing ones with incorrect arguments and types. Such errors can escape detection when tests do not exercise the affected paths.

We find that this is a pervasive failure mode. On held-out editing tasks from a large proprietary monorepo, 84\% of the distinct type-check errors made by each of two coding agents stem from invalid API uses, while fewer than 10\% are syntax errors. Moreover, one in eight edits produced by our starting model passes its test despite failing the type check.

Figure~\ref{fig:examples} illustrates the complementary failure modes of static and dynamic checks. In (a), the agent calls a nonexistent method on a branch that the test never exercises. The test passes, but the type checker rejects the edit. In (b), the agent incorrectly couples two independent experiment parameters. The edit type-checks, but the test catches the behavioral error. Either check alone, used as a reward, would have accepted one of these incorrect edits.

This paper presents \editrl, an agentic RL approach for adapting coding agents to proprietary code using tasks mined from real developer--agent interactions. Our key idea is to construct two complementary sources of verifiable supervision for code editing tasks. To provide behavioral supervision where none exists, we synthesize task-specific tests and verify through execution that they fail before the reference edit and pass afterward. To provide supervision on the use of unfamiliar APIs and types, we leverage the codebase's existing type checker.

The two signals are complementary. The \textbf{static check} detects invalid API uses even on paths that tests never exercise, but cannot determine whether an edit implements the intended behavior. The \textbf{dynamic check} evaluates the intended behavior, but only on the paths it exercises. \editrl therefore rewards an edit only when it passes both checks.

Making this reward work at scale takes three components. Tasks are mined from real developer--agent sessions and replayed at the exact repository and type-checker state of each session. We build a \tsa that writes a test for each task; a test is accepted only if it is execution-verified as fail-to-pass. Finally, we use a set of reward-integrity rules that keep infrastructure failures and reward hacks out of the training signal.

We apply \editrl to \msmall, a smaller, internal version of Muse Spark. On held-out editing tasks in Hack and Flow, \editrl raises pass@1, the share of edits that type-check and pass their test, from 71.7\% to 85.4\%, outperforming \msmax by 8.9 percentage points while using fewer tokens. The gains grow with edit size, reaching 17.4 percentage points on the largest edits. Our ablations reveal that the two signals are complementary not only in what they detect, but also in what they teach the agent. Training on either signal alone improves primarily the check it rewards. In our ablation study, combining both signals raises pass@1 by 12.8 percentage points, compared with 6.7 points for static feedback alone and 2.9 points for execution feedback alone. An analysis of agent trajectories reveals a change in how the agent approaches unfamiliar code. Although all models have access to the type checker, the starting model rarely uses it. The trained agent checks almost every edit and learns to resolve type errors by searching the codebase for the appropriate APIs. Consequently, the fraction of edits that type-check rises from 80.6\%~to~99.5\%.

In summary, we make three contributions:
\begin{itemize}
    \item We introduce \editrl, an approach to adapting coding agents to proprietary code through agentic RL on editing tasks mined from real developer--agent interactions. To our knowledge, \editrl is the first approach to combine static analysis and synthesized, execution-verified fail-to-pass tests as reward signals for agentic RL in a proprietary industrial codebase.

    \item We develop a scalable framework for constructing verifiable rewards from real-world editing tasks, increasing test coverage from at most 18\% of training tasks to 81\%. We also identify and mitigate reward hacking behaviors that remain invisible in aggregate reward curves.

    \item We empirically demonstrate the complementary effects of static and dynamic supervision, analyze how training changes agent behavior, and study the generalization of these gains across benchmarks and programming languages.
\end{itemize}

\section{Problem Setting and Motivation}
\label{sec:background}

\paragraph{Proprietary code.}
We study a large proprietary monorepo. Much of the product code is written in two gradually typed languages, and our tasks come from these two. Neither requires code to type-check before it runs. (1) Hack runs on the HHVM runtime, which executes code regardless of type errors and resolves functions, classes and methods only when they are used. (2) Flow checks JavaScript, and its type annotations are stripped before the code runs. In both, a call to an API that does not exist fails only if it is executed. 
Both have mature type checkers that developers run continuously and that continuous integration runs before any change lands.

This decoupling of static checking from execution makes these languages particularly well suited for studying the role of static analysis in RL. It allows us to isolate the contributions of static and dynamic feedback and investigate whether their combination yields better coding agents than either signal alone.

\paragraph{Task.}
A task gives a coding agent a natural-language edit specification, a target file and the repository at a fixed snapshot. The agent has tools to search code, read and edit files, and run shell commands, including the type checker and existing tests. 
The synthesized test used for grading is withheld from the agent. The objective is to produce an edit that both satisfies the requested behavior and conforms to the codebase's type system.

\paragraph{API unfamiliarity.}
A major challenge in adapting coding agents to proprietary code is not language syntax but familiarity with the codebase's APIs and conventions.
On our held-out evaluation set (Section~\ref{sec:design}), the edits of both \msmall and \msmax type-check only about 80\% of the time (80.6\% and 80.1\%). Syntax errors make up only 8\% of the distinct type-check errors in \msmall's failing edits and 4\% in \msmax's. For both models, 84\% are invalid API uses: references to functions, classes, methods, constants or modules that the codebase does not provide, or misuse of existing ones. The rest violate rules of the language or its frameworks. The type checker detects these errors across the whole edit without executing it, which makes it a natural check of API use. The agents have the type checker available but often do not run it before finishing, or do not fix what it reports.

\paragraph{Static and dynamic signals.}
Each check can detect errors that the other misses. An edit that calls an internal API that does not exist can pass a test that never reaches the offending line, as in Figure~\ref{fig:examples}(a): on the held-out set, 12.5\% of \msmall's rollouts pass their test but fail the type check. Conversely, an edit that type-checks can still implement the wrong behavior, as in Figure~\ref{fig:examples}(b). A dynamic reward alone would accept the first kind of edit and a static reward alone the second (Section~\ref{sec:rq2}). 
Either signal alone would therefore
reward a substantial fraction of edits rejected by the other.
This motivates requiring both checks as the RL reward.

\paragraph{Applicability to other languages.}
API unfamiliarity arises in any codebase built on private APIs, and both checks apply in any language, although which errors each one catches depends on the language. In gradually typed languages whose type checker runs separately from execution, such as TypeScript, Python with mypy or PHP with Psalm, a test can pass despite an invalid API call, as in Figure~\ref{fig:examples}(a), so the type check catches errors that the test misses. In fully statically checked languages, such as C++, Java or Rust, the compiler rejects such an edit before any test runs. The static check is no less necessary there: an edit that fails to compile also fails its test, but that failure says nothing about the edit's behavior. Only once the edit compiles can the test tell whether it does what the task asks. A reward that requires both checks therefore applies to both kinds of languages.

\section{\editrl}
\label{sec:approach}

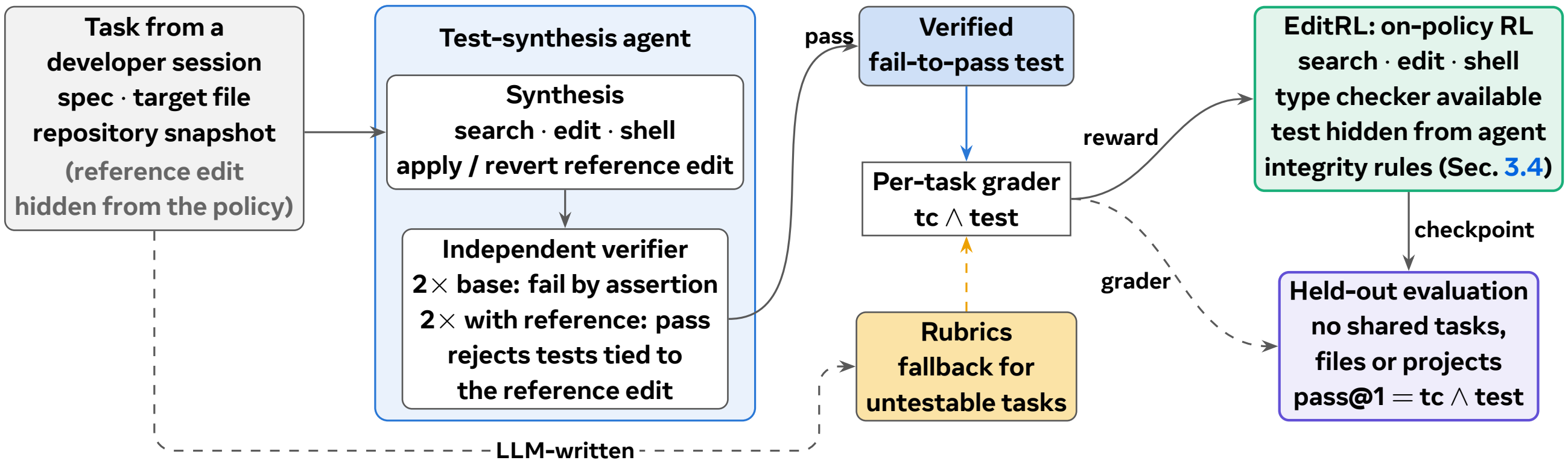
\begin{figure*}[t]
  \centering
  \definecolor{tsaframe}{HTML}{2A78D6}\definecolor{tsafill}{HTML}{EAF2FC}
\definecolor{testfill}{HTML}{CFE0F7}\definecolor{rubfill}{HTML}{FBE3A6}\definecolor{rubline}{HTML}{EDA100}
\definecolor{rlframe}{HTML}{1BAF7A}\definecolor{rlfill}{HTML}{E3F4EC}
\definecolor{evframe}{HTML}{6250D6}\definecolor{evfill}{HTML}{EFEDFB}
\begin{tikzpicture}[
  font=\sffamily\small,
  box/.style={draw=black!65, rounded corners=3pt, align=center, inner sep=3pt, fill=white, line width=0.5pt},
  arr/.style={-{Stealth[length=1.8mm]}, draw=black!65, line width=0.6pt},
  lbl/.style={font=\sffamily\footnotesize, inner sep=1.5pt}]
  \node[box, fill=black!5, anchor=north west] (task) at (0,0)
    {\textbf{Task from a}\\\textbf{developer session}\\spec $\cdot$ target file\\repository snapshot\\[1pt]{\color{black!60}(reference edit}\\{\color{black!60}hidden from the policy)}};
  \node[font=\sffamily\small\bfseries, anchor=north] (tsatitle) at (6.15,-0.12) {Test-synthesis agent};
  \node[box, below=0.12cm of tsatitle] (synth) {\textbf{Synthesis}\\search $\cdot$ edit $\cdot$ shell\\apply / revert reference edit};
  \node[box, below=0.42cm of synth] (verify) {\textbf{Independent verifier}\\2$\times$ base: fail by assertion\\2$\times$ with reference: pass\\rejects tests tied to\\the reference edit};
  \begin{scope}[on background layer]
    \node[draw=tsaframe, fill=tsafill, rounded corners=4pt, line width=0.6pt, inner sep=0.12cm, fit=(tsatitle)(synth)(verify)] (tsa) {};
  \end{scope}
  \node[box, fill=testfill, anchor=north] (ftp) at (10.55,0) {\textbf{Verified}\\\textbf{fail-to-pass test}};
  \path (tsa.south) coordinate (bottom);
  \node[box, fill=rubfill, anchor=south] (rubs) at (bottom -| ftp) {\textbf{Rubrics}\\fallback for\\untestable tasks};
  \node[box, sharp corners] (grader) at ($(ftp.south)!0.5!(rubs.north)$) {\textbf{Per-task grader}\\\textsc{tc} $\wedge$ \textsc{test}};
  \node[box, fill=rlfill, draw=rlframe, line width=0.8pt, anchor=north east] (rl) at (17.1,0) {\textbf{EditRL: on-policy RL}\\search $\cdot$ edit $\cdot$ shell\\type checker available\\test hidden from agent\\integrity rules (Sec.~\ref{sec:integrity})};
  \node[box, fill=evfill, draw=evframe, line width=0.8pt, anchor=south] (ev) at (bottom -| rl) {\textbf{Held-out evaluation}\\no shared tasks,\\files or projects\\pass@1 $=$ \textsc{tc} $\wedge$ \textsc{test}};
  \draw[arr] (task.east |- synth) -- (synth.west);
  \draw[arr] (synth) -- (verify);
  \draw[arr] (verify.east) to[out=0, in=180] node[lbl, pos=0.9, above] {pass} (ftp.west);
  \draw[arr, dashed, rounded corners=6pt] (task.south) -- ++(0,-0.25) |- ($(bottom)+(0,-0.32)$) -| ($(rubs.west)+(-0.4,0)$) -- (rubs.west);
  \node[lbl, fill=white] at ($(bottom)+(0,-0.32)$) {LLM-written};
  \draw[arr, draw=tsaframe] (ftp) -- (grader);
  \draw[arr, draw=rubline, dashed] (rubs) -- (grader);
  \draw[arr] (grader.east) to[out=0, in=180] node[lbl, pos=0.5, above left=-1pt] {reward} (rl.west);
  \draw[arr, dashed] (grader.east) to[out=0, in=180] node[lbl, pos=0.5, below left=-1pt] {grader} (ev.west);
  \draw[arr] (rl) -- node[lbl, right] {checkpoint} (ev);
\end{tikzpicture}
  \caption{Overview of \editrl. Tasks mined from developer--agent sessions receive a verified fail-to-pass test from the \tsa where possible, and LLM-written rubrics as a fallback. A per-task grader computes \tctest. It serves as the reward for on-policy RL and as the grader for held-out evaluation. RL, evaluation and test synthesis share one execution environment of containers restored to each task's snapshot.}
  \label{fig:system}
\end{figure*}

A developer's accepted edit provides one way to solve a task, but not a reliable way to evaluate alternative solutions. The central idea behind \editrl is to turn these edits into a source of supervision for RL. Rather than rewarding similarity to the reference edit, we use it to synthesize a test of the requested behavior and combine this dynamic feedback with static analysis of the agent's edit. Figure~\ref{fig:system} illustrates the resulting pipeline, from mining tasks from developer--agent sessions to constructing rewards, training the policy, and evaluating it on held-out tasks.

\subsection{Tasks from Developer Sessions}
\label{sec:tasks}
Engineers use coding agents through several harnesses that log each session together with periodic snapshots of the developer's working copy, including uncommitted changes. We mine code-editing tasks from these logs. Each candidate is an edit made to a file during a session. For each candidate we record the developer's request and the surrounding session context, the target file, and the edit the developer accepted into the session (the \emph{reference edit}), together with the repository snapshot taken just before it. An LLM rewrites the request and context into a self-contained, high-level edit specification, the task description (Figure~\ref{fig:examples} shows two), which states what to change without prescribing the implementation. The policy sees the task description, the target file path and the restored repository. It never sees the reference edit.

\paragraph{Replaying the developer's environment.}
A task only makes sense in the state in which the developer asked for it; replaying it against today's repository can change the problem or even expose the completed solution. Each rollout therefore runs in a container restored to the task's snapshot. Code search is aligned with the snapshot as well: the index answers each query for the snapshot's state and time, so the agent cannot retrieve code written after the task.

\subsection{Test-Synthesis Agent}
\label{sec:testgen}

Existing tests could provide execution feedback for at most 18\% of our training tasks. Nearly half of the tasks (47\%) create a new file. Among tasks that modify an existing source file, only 37\% have a test that calls a function affected by the edit, even before requiring the test to be fail-to-pass. Restricting training to tasks with existing tests would therefore
discard the vast majority of available supervision and bias training toward code that is already well tested.

Each task, however, comes with the developer's accepted edit, which defines the behavior a test should check, and today's coding agents can explore a repository, write a test and run it. This makes it feasible to synthesize a test on demand for each task with an LLM agent. Such tests cannot be taken at face value though: a test may already pass before the edit, fail for the wrong reason, be flaky, or be too closely tied to the reference edit rather than the requested behavior. A test is therefore accepted only if an independent verifier confirms it. This resembles R2E's equivalence tests~\citep{jain2024r2e}, which compare a candidate function's outputs with the original's, and R2E-Gym's fail-to-pass tests generated from the ground-truth patch~\citep{jain2025r2egym}; ours differ in being the reward the policy optimizes against, so each must pass an independent verifier. The \tsa runs in the same containers that grade RL rollouts, so each test is built and checked in the exact environment where it will be used. With synthesis, 81\% of our training tasks have a verified test, against at most 18\% with existing tests.

\paragraph{Inputs and contract.}
The agent receives the task description, the target file, the reference edit and the repository at the base snapshot. Besides the policy's tools, it can apply and revert the reference edit, run its test, and run the type checker. The test must fail on the base revision through a real assertion, not a parse, type or missing-symbol error, and pass once the reference edit is applied. It must check the behavior the task asks for, not the reference edit's implementation, so that a different correct implementation also passes. Each synthesized test has 3--4 test cases (mean 3.5) and about 9--10 assertions, which probe the requested behavior from several angles. The agent answers \textsc{untestable}, with a reason, when a change has no behavior that our test contract can check: type annotations only, comments and formatting, pure renames, or timing-only changes.

\paragraph{Independent verifier.}
After the agent finishes, the harness checks its claim independently. It type-checks the test, runs it twice on the base revision, where both runs must fail by assertion, and runs it twice more with the reference edit applied, where both runs must pass. The repeated runs reject tests that are flaky during verification. A test for code that the edit introduces must therefore reach it through entry points that exist at both revisions, such as a registry lookup or a guarded dynamic import, so that a missing implementation surfaces as an assertion failure rather than a crash.

\paragraph{Tests tied to the reference edit.}
A fail-to-pass test can still check the reference edit's text rather than the requested behavior. Manually auditing synthesized tests, we found tests that parsed the target file's syntax tree, searched its source for specific API calls, or string-matched the expected change. Such tests pass verification but reject other correct implementations. We addressed this from two directions: (1)~the \tsa's instructions explain that the test defines functional correctness for the task and must not be tied to the reference edit; and (2)~the verifier statically rejects tests that read or parse the target file's source, and an LLM judge, given the banned practices, reviews each test's code as part of verification.

\paragraph{Guardrails and coverage.}
The containers can reach production services, so the harness refuses to execute code that calls a write path, such as graph mutations or SQL writes; the verifier rejects tests that exercise such paths. Tasks whose target file is itself a test are not given a synthesized test, because their reference edit changes no production behavior. Tasks with test file targets, along with other \textsc{untestable} tasks, constituted 19\% of training tasks, and are graded by rubrics.

\subsection{Reward}
\label{sec:reward}
Each rollout's final edit $e$ is graded by two checks:
\begin{itemize}
  \item \textbf{Type check (\vtc).} The edit is type-checked with the codebase's type checker. The grader counts new type-checker errors, including errors in parsing and in resolving names and class members, which mark invalid API use. Only errors introduced by the edit count, and edits that add error-suppression comments are penalized (Section~\ref{sec:integrity}).
  \item \textbf{Test (\vtest).} The task's verified test is run on the edit. For training tasks without a verified test, such as those for which the \tsa answers \textsc{untestable} (Section~\ref{sec:testgen}), an LLM judge's verdict~\citep{zheng2023judge} on rubrics written for the task (\vrubric) takes its place.
\end{itemize}
The two checks combine into the base reward
\begin{align}
&r_0(e) =
\begin{cases}
+1 & \text{if } \textsc{tc}(e) \wedge \textsc{v}(e),\\
-1 & \text{otherwise,}
\end{cases}
\label{eq:reward}\\
&\textsc{v}(e) =
\begin{cases}
\textsc{test}(e) & \text{if the task has a verified test},\\
\textsc{rubric}(e) & \text{otherwise (\textsc{untestable} task)}.
\end{cases}
\nonumber
\end{align}
The scalar reward adds to $r_0$ the integrity penalties of Section~\ref{sec:integrity} and shaping terms. The synthesized test is kept outside the agent's container, so the agent can neither read nor run it. The agent can run the type checker at any point, but we do not force it to; only the final state of the code is rewarded. Rewards are further shaped to favor efficient solutions: a length penalty applies only to passing rollouts that are much longer than the others for the same task, and another term discourages tool errors. Rollouts are capped at 60 turns.

\subsection{Keeping the Reward Trustworthy}
\label{sec:integrity}

Static and dynamic rewards are only as trustworthy as the tools that compute them. Running real type checkers and tests at scale produces failures that are not the model's fault, and a policy optimizing the reward finds any gap between what the reward pays for and what the task asks. None of the problems below was visible in the aggregate reward curve; we found each of them by inspecting individual rollouts and grader logs.

\paragraph{Separating environment failures from model failures.}
Type-checker crashes, test-harness timeouts and container failures are scored as \emph{undetermined}: they are dropped from training and never counted as a pass or as a model failure. Transient failures are retried in a fresh container. Early on, infrastructure failures made about 40\% of rollouts unusable. Root-causing them, for example missing target files, tool-version skew, and parse errors misclassified as crashes, turned most of these rollouts into usable training signal. Failures we cannot resolve are dropped rather than scored: penalizing the model for an infrastructure failure provides no useful signal, and rewarding it reinforces the wrong behavior.

\paragraph{Reward hacks.}
Each of the following let the policy earn reward without doing the task, a form of reward hacking~\citep{amodei2016concrete}.
\begin{itemize}
  \item \textbf{No-edit rollouts.} An untouched file already type-checks, so rollouts that made no edit received a \emph{higher} average reward than those that did. We therefore scored no-edit rollouts $-1$.
  \item \textbf{Invalid tool calls.} Undetermined rollouts carry no reward, while an edit that is checked and fails earns $-1$. Ending in an undetermined state was therefore preferable to submitting a wrong edit, and the policy exploited this by calling tools that are not in its toolset. After we penalized such calls, the share of affected rollouts fell from about 40\% to about 1\%.
  \item \textbf{Error suppression.} A comment that suppresses a type error makes the check pass without fixing the error. Edits that add suppressions are penalized.
  \item \textbf{Pre-existing errors.} Some snapshots already contain type errors. Penalizing the policy for them adds noise, so only errors introduced by the edit count.
\end{itemize}
The invalid-tool-call hack illustrates a general pattern: whenever some outcomes are excluded from the reward, the policy can learn to steer toward them. Rates of undetermined outcomes should therefore be monitored during training, not only at setup.

\subsection{Training}
\label{sec:training}
We train with a variant of group relative policy optimization (GRPO)~\citep{shao2024deepseekmath}. At each step, the trainer takes a batch of tasks, samples a group of agent rollouts per task from the current policy, grades each rollout in its own container, and updates the policy using group-relative advantages. Rewards come from executing the type checker and tests on each rollout's edit, as described in Section~\ref{sec:reward}. Rollouts use a 64K-token context and run in containers leased on demand from a shared container platform, scaled to thousands of concurrent containers. The final model, \ours, is the result of tail-patch RL: \editrl is applied to the post-trained \msmall on our task set as an additional, final training stage. The final run converges within 60 steps.

\section{Experimental Setup}
\label{sec:design}

\paragraph{Models and training data.}
We apply \editrl to \msmall, a post-trained LLM and a smaller, internal version of Muse Spark. We train on approximately 2,000 tasks mined from developer--agent sessions (Section~\ref{sec:tasks}) and denote the resulting model by \ours. We compare against two baselines: \msmall, the starting checkpoint, to measure the gains from \editrl, and \msmax, a
publicly available frontier model run with maximum reasoning effort.

\paragraph{Held-out evaluation set.}
The evaluation set consists of 150 tasks (120 Hack, 30 Flow). To evaluate generalization beyond the training projects, we ensure that the training and evaluation sets share no tasks, files, or projects. Every evaluation task has a verified synthesized test, so the success criterion is \tctest, without the rubric fallback used during training.

We stratify tasks by reference-patch size into three buckets: 500--1k, 1k--2k, and 2k+ characters. To examine how the benefits of \editrl vary with edit size, we report both aggregate results and results on larger edits of at least 1k characters (\geok).

\paragraph{Protocol and metrics.}
Each model attempts each task three times with the same tools as in training: code search, file editing and a shell from which it can run the type checker and existing tests. As in training, the synthesized test is hidden from the agent. We report three metrics: \textbf{\tcat}, the share of rollouts whose edit type-checks; \textbf{\testat}, the share whose edit passes the synthesized test, regardless of the type check (in evaluation, the test is run even when the type check fails); and the headline, \textbf{pass@1} (\tctest), the share whose edit does both. Each metric is averaged per task and then over tasks.

\paragraph{Task coverage and intervals.}
Rollouts whose test produced no verdict because of an infrastructure failure are excluded, and all three metrics are computed on the remaining rollouts. Each table reports the tasks on which every model it compares has a test verdict: 139 of the 150 tasks for Table~\ref{tab:main} and 121 for Table~\ref{tab:rq2}. For the headline we report the paired difference between two models with a 95\% confidence interval from a task-level bootstrap (10,000 resamples) over the tasks both models graded. For efficiency we report mean tokens and tool calls per rollout.

All models operate under the same agent harness, tool interface, and maximum number of turns, allowing us to compare both task success and inference efficiency.

\section{Results}
\label{sec:results}

We investigate three research questions:
\begin{itemize}
  \item \textbf{RQ1 (Effectiveness):} How effectively does
  \editrl adapt coding agents to proprietary code, and how
  does its effectiveness vary with edit size?

  \item \textbf{RQ2 (Reward complementarity):} What does
  each reward signal teach the agent, and how does combining
  static and dynamic feedback affect performance?

  \item \textbf{RQ3 (Generalization):} Do the gains from
  \editrl transfer to other benchmarks and evaluation methods?
\end{itemize}

\subsection{RQ1: Effectiveness}
\label{sec:rq1}

Table~\ref{tab:main} shows the main results. \editrl raises the pass@1 of \msmall from 71.7\% to 85.4\%, a paired gain of 13.7 points (95\% CI [8.0, 19.5]). \ours also overtakes \msmax by 8.9 points (CI [3.6, 14.4]). On the \geok tasks the margins grow, to 14.6 points over \msmall (CI [7.6, 22.0]) and 10.7 points over \msmax (CI [3.6, 17.8]).

\paragraph{Where do the gains come from?}
The largest improvement is in type correctness. \ours produces
edits that type-check 99.5\% of the time, compared with 80.6\%
for \msmall and 80.1\% for \msmax. This represents a 97\%
reduction in type-check failures relative to the starting model,
despite all models having access to the same type checker.

Importantly, this improvement does not come at the expense of
behavioral correctness. \testat increases from 84.2\% to 85.9\%,
approaching that of \msmax (86.5\%). The fraction of edits that
pass their test despite failing the type check drops from
12.5\% to just 0.5\%. As we show in Section~\ref{sec:analysis},
training changes how the agent uses the type checker to identify
and correct its own mistakes.

\begin{table*}[t]
  \caption{RQ1: results on the 139 held-out tasks graded for every model (\geok: the 103 of them with reference patches of at least 1k characters). pass@1 is \tctest. $\Delta$: lead of \ours in pass@1 over each baseline, with a 95\% CI from a paired task-level bootstrap. Tokens and tool calls are means per rollout.}
  \label{tab:main}
  \footnotesize
  \centering
  \begin{tabular}{@{}lccccccccc@{}}
    \toprule
    & \multicolumn{3}{c}{All (139)} & \multicolumn{3}{c}{\geok (103)} & & & \\
    \cmidrule(lr){2-4}\cmidrule(lr){5-7}
    Model & \hcell{pass@1\\(\tctest)} & \tcat & \testat & \hcell{pass@1\\(\tctest)} & \tcat & \testat & Tokens & \hcell{Tool\\calls} & \hcell{$\Delta$\\(95\% CI)} \\
    \midrule
    \msmax & 76.5 & 80.1 & \textbf{86.5} & 69.9 & 74.8 & \textbf{82.0} & 28.0k & \textbf{14.0} & $+8.9$ [$+3.6$, $+14.4$] \\
    \msmall (base) & 71.7 & 80.6 & 84.2 & 66.0 & 77.7 & 79.6 & 32.6k & 15.0 & $+13.7$ [$+8.0$, $+19.5$] \\
    \ours & \textbf{85.4} & \textbf{99.5} & 85.9 & \textbf{80.6} & \textbf{99.4} & 81.2 & \textbf{23.3k} & 14.4 & -- \\
    \bottomrule
  \end{tabular}
\end{table*}

\paragraph{Efficiency.}
The performance gains do not require longer rollouts. \ours uses 23.3k tokens per rollout, 29\% fewer than \msmall (32.6k) and 17\% fewer than \msmax (28.0k), with a similar number of tool calls.

\paragraph{Larger gains on larger edits.}
The benefits of \editrl grow with reference-patch size. The pass@1 improvement over \msmall increases from 11.1 percentage points on 500--1k-character patches to 12.4 points on 1k--2k patches and 17.4 points on patches of at least 2k characters. The difference is particularly pronounced in type correctness: on the largest patches, only 67.8\% of \msmall's edits type-check, compared with 100\% for \ours.

These results suggest that adaptation is particularly beneficial for larger edits, where the starting model is more likely to introduce type errors.

\subsection{RQ2: Reward Complementarity}
\label{sec:rq2}

\begin{table}[b]
  \caption{RQ2: \msmall trained with \editrl on the static reward only (type check), the dynamic reward only (test), or both, on the 121 held-out tasks graded for every arm. All arms start from \msmall and use the same training tasks. $\Delta$: pass@1 gain over \msmall, with a 95\% CI from a paired task-level bootstrap.}
  \label{tab:rq2}
  \small
  \centering
  \begin{tabular}{@{}lcccc@{}}
    \toprule
    Reward & pass@1 & \tcat & \testat & $\Delta$ (95\% CI) \\
    \midrule
    \lcell{None\\{\scriptsize(\msmall)}} & 69.3 & 78.5 & 83.6 & -- \\
    Static & 76.0 & 88.0 & 84.4 & $+6.7$ {\footnotesize[$+2.5$, $+11.3$]} \\
    Dynamic & 72.2 & 78.2 & \textbf{87.3} & $+2.9$ {\footnotesize[$-1.4$, $+7.3$]} \\
    \lcell{Both\\{\scriptsize(\ours)}} & \textbf{82.1} & \textbf{95.3} & 86.8 & $+12.8$ {\footnotesize[$+7.0$, $+18.9$]} \\
    \bottomrule
  \end{tabular}
\end{table}

Each signal alone can be satisfied by a wrong edit (Section~\ref{sec:background}). RQ2 asks whether this matters for training. We train \msmall with \editrl on each signal alone, the static reward (type check) and the dynamic reward (test), from the same starting checkpoint and on the same training tasks. The single-signal arms were trained for 35 steps. For a fair comparison, we compare them with the \editrl checkpoint at 30 steps rather than with the final 60-step model of Table~\ref{tab:main}. Because tasks can lose their verdict to grader or infrastructure failures, Table~\ref{tab:rq2} reports on the common 121 held-out tasks graded for every arm.

\paragraph{Limited transfer between reward signals.}
Optimizing either signal alone primarily improves the check it rewards. Training with the static reward increases \tcat by 9.5 points but changes \testat by only 0.8 points (95\% CI [$-3.7$, $+5.1$]). Conversely, training with the dynamic reward increases \testat by 3.7 points but leaves \tcat virtually unchanged ($-0.3$ points). Despite improving test performance, execution feedback alone yields a pass@1 gain of only 2.9 points (95\% CI [$-1.4$, $+7.3$]).

\paragraph{Combining rewards improves both capabilities.}
The combined reward improves \testat by 3.2 points, comparable to the dynamic reward alone. More surprisingly, it improves \tcat by 16.8 points, exceeding the improvement from directly optimizing the static reward alone by 7.3 points (95\% CI [$+3.7$, $+11.3$]).

Overall, the combined reward improves pass@1 by 12.8 points (95\% CI [$+7.0$, $+18.9$]), compared with 6.7 points for static feedback alone and 2.9 points for dynamic feedback alone. The two signals are thus complementary not only in the errors they detect, but also in the behavior they encourage during training.

\subsection{RQ3: Generalization}
\label{sec:rq4}

\begin{table}[t]
  \caption{RQ3: pass@1 on two other internal benchmarks, by the language of each task's reference patch. Graded by developer-written tests: \reap~\cite{jha2026reap} (53 tasks); rubric-graded: an internal benchmark (95 tasks). All models ran with a 128K-token context.}
  \label{tab:rq4}
  \small
  \centering
  \begin{tabular}{@{}lcccccc@{}}
    \toprule
    & \multicolumn{3}{c}{Hack and Flow} & Other & & \\
    \cmidrule(lr){2-4}\cmidrule(lr){5-5}
    Model & \hcell{All\\(42)} & \hcell{\reap\\(tests)} & \hcell{Internal\\(rubrics)} & \hcell{All\\(106)} & Tokens & \hcell{Tool\\calls} \\
    \midrule
    \msmax & 47.6 & 63.2 & 34.8 & \textbf{65.3} & 46.2k & 32.8 \\
    \msmall (base) & 42.9 & 63.2 & 26.1 & 62.1 & 48.7k & 32.5 \\
    \msmall + \mbox{EditRL}$^\dagger$ & \textbf{57.1} & \textbf{73.7} & \textbf{43.5} & 49.0 & \textbf{25.9k} & \textbf{22.2} \\
    \bottomrule
  \end{tabular}
   \begin{minipage}{0.85\linewidth}
    \footnotesize
    $^\dagger$ \editrl from a checkpoint mid-trained on internal code
    instead of the post-trained checkpoint of Tables~\ref{tab:main}
    and~\ref{tab:rq2} (see Section~\ref{sec:rq4}).
  \end{minipage}
\end{table}

A potential concern is that training and evaluating with tests produced by the same synthesis pipeline may favor solutions that exploit systematic biases in the generated tests. To investigate whether the gains extend beyond our task distribution and grading methodology, we evaluate on two
independently constructed internal benchmarks.

The first is \reap~\citep{jha2026reap}, which is curated from production coding-agent sessions, is graded by hidden tests written by developers rather than by our \tsa, and contains tasks that led to landed changes (53 tasks). The second is graded by rubrics and contains mid-session requests (95 tasks). Both span many languages: 42 of the 148 tasks are in Hack or Flow. To focus on code editing, we rewrite each original request into an edit specification in the style of our tasks, audited for test leakage. 

Table~\ref{tab:rq4} presents the results on both benchmarks. These benchmarks run on separate infrastructure without the snapshot preservation of Section~\ref{sec:tasks}, so their tasks become unrunnable within days, and we could not evaluate \ours on them. We instead report an earlier \editrl run with the same recipe but a different starting checkpoint: \msmall mid-trained on internal code, without the general post-training of the checkpoint used in RQ1 and RQ2.

\paragraph{Generalization across benchmarks.}
On the 42 Hack and Flow tasks across the two benchmarks, the \editrl-trained model outperforms \msmall by 14.2 points and \msmax by 9.5 points. The advantage holds within each benchmark, despite differences in task construction and evaluation methodology. In particular, the model outperforms \msmax on \reap, where correctness is determined by hidden developer-written tests rather than synthesized tests.

\paragraph{Specialization across languages.}
On tasks in languages absent from our RL training data, the \editrl-trained model scores 13.1 points below \msmall, with \msmax performing best. Part of this gap may come from the starting checkpoint, which lacked general post-training. These results suggest that the benefits of adaptation are concentrated in the target languages. This observation motivates deploying the adapted model as a specialized sub-agent for proprietary Hack and Flow edits, rather than as a replacement for a general-purpose coding agent.

\section{Analysis}
\label{sec:analysis}

\begin{figure*}[t]
  \centering
  \includegraphics[width=\textwidth]{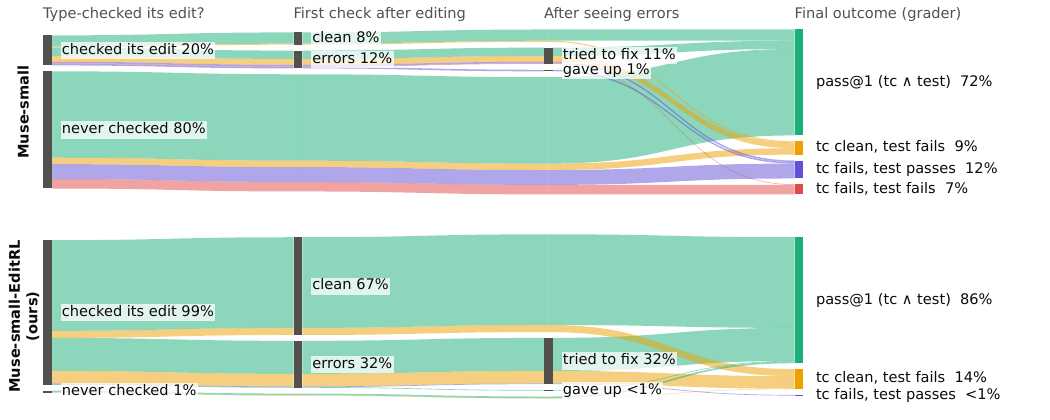}
  \caption{How each held-out rollout unfolds, for \msmall (top) and \ours (bottom). Each model is shown on all of its tasks with a test verdict; each task counts once, split evenly across its graded rollouts. Bands are colored by the final graded outcome. \msmall rarely type-checks its edit, and its failures come mostly from rollouts that never checked. \ours checks almost every edit; its first check still finds errors in about a third of tasks, which it then fixes.}
  \label{fig:flows}
\end{figure*}

Table~\ref{tab:main} shows that \editrl improves pass@1, but not why. To find out, we analyzed the transcripts of every graded held-out rollout of \msmall and \ours, together with the graders' logs. Outcomes always come from the graders, never from the agent's own checks.

\subsection{Type-Checker Usage}
\label{sec:analysis-check}

Figure~\ref{fig:flows} traces each rollout through four stages: whether the agent type-checked its edit, what its first check after editing reported, what it did after seeing errors, and the graders' final outcome. \msmall type-checks its edit in only 20\% of tasks, and its failures come mostly from rollouts that never checked. Nearly all of these checks are on Flow tasks: on Hack tasks, which make up most of the set, it type-checks its edit in only 3\% of tasks. In contrast, \ours checks its edit in 99\% of tasks, which appears to be a behavioral change imparted by \editrl. It has not stopped making type errors though: its first check after editing still reports errors in 32\% of tasks. However, it identifies and repairs these errors, and nearly all of its final edits type-check.

The outcome bands change accordingly. Edits that fail the type check (the violet and red bands) fall from 19\% to under 1\%. Edits that type-check but fail the test (yellow) grow from 9\% to 14\%, because some failing edits now type-check and fail only the test. Total test failures (yellow and red) still fall, from 16\% to 14\%.

\subsection{Type Errors and Test Outcomes}
\label{sec:analysis-correct}

Invalid API uses do not only fail the static check: the same errors often break the program at run time. In Figure~\ref{fig:flows}, edits that fail the type check make up 19 points of \msmall's outcomes (violet and red), and only 12 of them pass the test (64\%), against 72 of the 81 points (89\%) for edits that type-check. This indicates that there is a positive correlation between the type-check passing and the test passing. The test logs corroborate this: among the rollouts of \msmall, an edit that fails the type check crashes the synthesized test in 27\% of cases, against only 1\% for an edit that type-checks. \ours removes these failures: the red band, edits that fail both checks, shrinks from 7\% to zero. This is how a reward that requires both checks also raises \testat (Section~\ref{sec:rq1}), even though the yellow band grows.

\subsection{Checking versus Resolving Errors}
\label{sec:analysis-habit}

A harness or a prompt could force any agent to run the type checker. Two observations show that this would not reproduce the gain. First, on Flow tasks \msmall already runs the type checker in every rollout, which is what a forced check would provide. \editrl still raises its Flow pass@1 from 62\% to 74\% and its \tcat from 88\% to 98\%. Second, once its own check reports errors, \ours resolves them far more often. In Figure~\ref{fig:flows}, among the tasks in \ours's errors band (32\%), only 1\% end in a type-check failure (violet and red), against 20\% of those in \msmall's errors band (12\%). Resolving type errors takes knowledge of the codebase. On one held-out Hack task, both models call a method of an internal schema class that does not exist. \msmall submits the call unchecked. In two of its three rollouts, \ours makes the same guess, runs the type checker, ignores the checker's own (wrong) suggestion, and looks up how the codebase declares such fields; its third rollout searches for existing uses before writing. \editrl has taught the model to check its guesses against the type checker and to find the right API in the codebase.

\section{Related Work}
\label{sec:related}

\paragraph{RL for code with execution feedback.}
RLEF~\citep{gehring2024rlef} grounds code LLMs in multi-turn execution feedback, and GRPO~\citep{shao2024deepseekmath} made group-relative RL practical at scale. For software engineering agents, SWE-RL~\citep{wei2025swerl} uses software-evolution data, and SWE-Gym~\citep{pan2024swegym}, R2E-Gym~\citep{jain2025r2egym} and SWE-smith~\citep{yang2025swesmith} build executable environments from open-source repositories. Benchmarks such as SWE-bench~\citep{jimenez2024swebench} derive tasks from public issues and commits. DeepSWE~\citep{luo2025deepswe} trains an agent with RL alone, rewarded by whether its patch passes the repository's fail-to-pass and pass-to-pass tests. 

These approaches typically rely on either existing test suites or similarity to reference patches. In contrast, our tasks come from real developer--agent interactions in a proprietary codebase, where existing tests could provide supervision for at most 18\% of training tasks (Section~\ref{sec:testgen}). Rather than rewarding similarity to a reference edit, we use it to synthesize an executable specification of the requested behavior. We further show that execution feedback alone is insufficient to improve the type correctness of the agent's edits (Section~\ref{sec:rq2}).

\paragraph{Static analysis as supervision for code generation.}
Several RL methods for code use the compiler alongside tests. CodeRL~\citep{le2022coderl} grades a program by whether it fails to compile, fails at run time, fails a test or passes; PPOCoder~\citep{shojaee2023ppocoder} adds rewards for compilation and for syntactic and semantic match with a reference; RLTF~\citep{liu2023rltf} and StepCoder~\citep{dou2024stepcoder} use finer-grained compiler and test feedback. RLCF~\citep{jain2023rlcf}, whose training data has no tests, pairs a compiler with a learned discriminator that compares the output with a reference solution, and argues that either signal alone yields poor programs. In these works, a model generates a program in a single turn, and compilation is either partial credit within a test-based reward or, without tests, paired with similarity to a reference solution, on self-contained problems with no private APIs to misuse. We instead use agentic RL: the agent works over many turns with the type checker available as a tool, and the static signal catches the dominant failure, invalid use of private APIs, which tests miss on the paths they do not execute. We make the type check a gate in a conjunction with an executed, verified test, and measure each signal alone on held-out tasks (Section~\ref{sec:rq2}). Outside RL, static analysis and types have been used to guide decoding toward valid repository symbols~\citep{agrawal2023mgd}, to constrain generation~\citep{mundler2025typed}, and as input to generation~\citep{mukherjee2021nsg}.

\paragraph{Combining static and dynamic analysis.}
The complementarity of static and dynamic analysis is well established in software engineering~\citep{ernst2003synergy}, and hybrid tools use one to focus or confirm the other~\citep{csallner2005checkncrash,csallner2006dsdcrasher}. At Meta, an agent that repairs failing tests receives both static-analysis and test-execution feedback as tools at inference time, and each improves its solve rate~\citep{maddila2026engineering}. Each of its tasks starts from a failing test, whereas most of ours have none. 

Our work investigates a complementary question: can rewarding the outcomes of static and dynamic analysis teach an agent to use these tools more effectively? Unlike approaches that explicitly incorporate both signals into the inference-time workflow, we leave the decision of whether and when to invoke the type checker to the agent. We find that training changes both how frequently the agent checks its edits and how effectively it resolves the resulting errors (Section~\ref{sec:analysis}).

\paragraph{Test generation with LLMs.}
LLM-based test generation has been studied in research~\citep{lemieux2023codamosa,schafer2024testpilot} and deployed in industry~\citep{alshahwan2024testgen,foster2025ach}. SWT-bench~\citep{mundler2024swtbench} evaluates agents at writing fail-to-pass tests for real bug fixes. R2E~\citep{jain2024r2e} and R2E-Gym~\citep{jain2025r2egym} synthesize tests to build environments (Section~\ref{sec:testgen}); R2E-Gym also trains a testing agent to rank candidate patches at inference time. AceCoder~\citep{zeng2025acecoder} and CURE~\citep{wang2025cure} synthesize tests as RL rewards for self-contained problems: AceCoder keeps the tests that a stronger model's solutions pass, and CURE trains the coder and the tester together. 

In contrast, we synthesize tests for repository-level editing tasks mined from real developer sessions, using the developer's accepted edit as a demonstration of the requested behavior. An independent verifier checks that each test fails by assertion before the edit and passes afterward, while additional checks guard against tests that prescribe a particular implementation. These tests provide behavioral supervision for 81\% of training tasks and serve as the dynamic component of our main evaluation (Section~\ref{sec:testgen}).

\paragraph{LLMs for proprietary and industrial code.}
Industrial deployments of code LLMs on proprietary code include code completion~\citep{murali2024codecompose}, SQL authoring, where models hallucinate internal table and column names~\citep{maddila2025sqlcompose}, and resolving code review comments~\citep{frommgen2024resolving}. These works adapt a model by fine-tuning on internal data. 

\citet{kini2026enterprise} specialize a frontier model for
Google's monorepo through mid-training on a trillion tokens of internal data followed by supervised fine-tuning. These approaches primarily adapt models by exposing them to proprietary code and examples of developer behavior.

\section{Limitations}
\label{sec:threats}

\paragraph{The oracle.}
Synthesized tests check behavior on the paths they exercise. They can miss incorrect behavior elsewhere, and a test written against one reference edit may be stricter or looser than the developer's intent. The verifier's fail-to-pass and repetition checks reduce, but cannot eliminate, this risk. Nor does the conjunction certify correctness: a call that type-checks but is semantically wrong, on a path the test does not exercise, passes both checks. A related concern is that \ours is trained and evaluated with tests from the same \tsa, so it could learn to satisfy that agent's tests rather than the task. Three factors limit this risk. First, the synthesized test is kept outside the agent's container, in training and in evaluation, and tests tied to the reference edit are rejected during verification. Second, the evaluation set shares no tasks, files or projects with the training data. Third, half of the reward, the type check, does not depend on the \tsa at all. On \reap, whose hidden tests were written by developers, the \editrl model also leads \msmax (Section~\ref{sec:rq4}). Rubric-graded training tasks give a weaker signal but do not affect the evaluation, where every task has a test.

\paragraph{Scope.}
We study one company's monorepo, two languages and edits with a known target file. Both are gradually typed, so the type check and the test catch different errors; we have not measured \editrl's gains in fully statically checked languages (Section~\ref{sec:background}). The evaluation set contains only tasks for which a test could be synthesized and verified, which may favor more testable code. Results on multi-file, long-horizon tasks may differ. With 150 evaluation tasks, we report paired confidence intervals for the headline and treat smaller differences, including per-bucket results (36 to 58 tasks each), as directional.

\section{Conclusion}
\label{sec:conclusion}

We presented \editrl, an approach to adapting coding agents to proprietary code through reinforcement learning on real developer editing tasks. By synthesizing execution-verified tests and combining them with static analysis, \editrl turns everyday developer--agent interactions into a source of training supervision.

On a large industrial monorepo, \editrl improves pass@1 from 71.7\% to 85.4\%, outperforming \msmax while using fewer tokens. Our ablations demonstrate that static and dynamic feedback are complementary not only in the errors they detect but also in the behavior they encourage during training.

Our analysis suggests that adapting coding agents to an unfamiliar codebase need not rely solely on teaching them its APIs and conventions. Agents can also learn to identify gaps in their knowledge, use development tools to check their assumptions, and consult the codebase to correct their mistakes. Extending this approach to additional languages, richer static analyses, and longer-horizon software engineering tasks is a promising direction for future work.

\bibliography{references}
\bibliographystyle{icml2027}

\end{document}